\documentclass[%
 reprint,
 amsmath,amssymb,
 aps,
 prl,
 superscriptaddress,
 nobibnotes,
]{revtex4-2}

\usepackage{graphicx}
\usepackage{dcolumn}
\usepackage{bm}

\usepackage[english]{babel}

\usepackage{mathrsfs}
\usepackage[T1]{fontenc}
\usepackage[utf8]{inputenc}
\usepackage[table, dvipsnames]{xcolor}		
\usepackage{verbatim}
\usepackage{hyperref}
\usepackage[capitalise]{cleveref}
\usepackage[mathlines]{lineno}

\usepackage{svg}
\usepackage{siunitx}						
\usepackage{mathtools}						
\usepackage{physics} 						
\usepackage{braket} 						
\usepackage{MnSymbol}
\usepackage{enumitem}                       
\usepackage{multirow}                       
\usepackage{array}     
\usepackage{bbm} 

\newcommand{\efield}{\mathcal{E}}

\DeclareSIUnit\fs{fs}						
\DeclareSIUnit\eV{eV}						
\DeclareSIUnit\au{a.u.}						

\begin{document}

\preprint{APS/123-QED}

\title{Sensing ultrafast very-strong coupling through photoelectron spectroscopy}

\author{Jakob Nicolai Bruhnke}
\thanks{These authors contributed equally to this work.}
\affiliation{Department of Physics, Lund University, Box 118, SE-221 00 Lund, Sweden}
\author{Wankai Li}
\thanks{These authors contributed equally to this work.}
\affiliation{Institute of Atomic and Molecular Physics, Jilin University, Changchun 130012, China}
\affiliation{Jilin Provincial Key Laboratory of Transient Quantum Process Control and Application, Jilin University, Changchun 130012, China}
\author{Yue Lei}
\affiliation{Institute of Atomic and Molecular Physics, Jilin University, Changchun 130012, China}
\affiliation{Jilin Provincial Key Laboratory of Transient Quantum Process Control and Application, Jilin University, Changchun 130012, China}
\author{Sizuo Luo}
\affiliation{Institute of Atomic and Molecular Physics, Jilin University, Changchun 130012, China}
\affiliation{Jilin Provincial Key Laboratory of Transient Quantum Process Control and Application, Jilin University, Changchun 130012, China}
\author{Kiyoshi Ueda}
\thanks{Contact author: kiyoshi.ueda@tohoku.ac.jp}
\affiliation{Institute of Atomic and Molecular Physics, Jilin University, Changchun 130012, China}
\affiliation{Department of Chemistry, Tohoku University, Sendai 980-8578, Japan}
\author{Dajun Ding}
\thanks{Contact author: dajund@jlu.edu.cn}
\affiliation{Institute of Atomic and Molecular Physics, Jilin University, Changchun 130012, China}
\affiliation{Jilin Provincial Key Laboratory of Transient Quantum Process Control and Application, Jilin University, Changchun 130012, China}
\author{Jan Marcus Dahlström}
\thanks{Contact author: marcus.dahlstrom@fysik.lu.se}
\affiliation{Department of Physics, Lund University, Box 118, SE-221 00 Lund, Sweden}
\author{Dongdong Zhang}
\thanks{Contact author: dongdongzhang@jlu.edu.cn}
\affiliation{Institute of Atomic and Molecular Physics, Jilin University, Changchun 130012, China}
\affiliation{Jilin Provincial Key Laboratory of Transient Quantum Process Control and Application, Jilin University, Changchun 130012, China}



\date{\today}

\begin{abstract}
\noindent The very-strong coupling (VSC) regime is realized when the two dressed states of a strongly-coupled quantum system are repelled to such an extent that they hybridize with intruder states. {Experimental studies of the very-strong coupling regime have so far been confined to cavity quantum electrodynamics systems.}We report on the experimental realization of the VSC regime through intense infrared laser pulses. We show through Floquet theory and numerical calculations of the three-dimensional time-dependent Schrödinger equation that the ensuing Landau-Zener dynamics is highly dependent on the laser parameters---in particular the pulse envelope. 
Photoelectron momentum distributions are then used for sensing the VSC regime. Angular momentum is used to distinguish between the adiabatic and diabatic paths that the system undergoes on ultrafast timescales.
We establish alkali atoms as a fundamental platform for
ultrafast quantum control in the VSC regime using intense laser fields, and propose future research directions that refine this control through pulse shaping techniques and the study of Landau-Zener-Stückelberg interference.
\end{abstract}

\maketitle

\begin{figure}[t]
    \centering
    \includegraphics{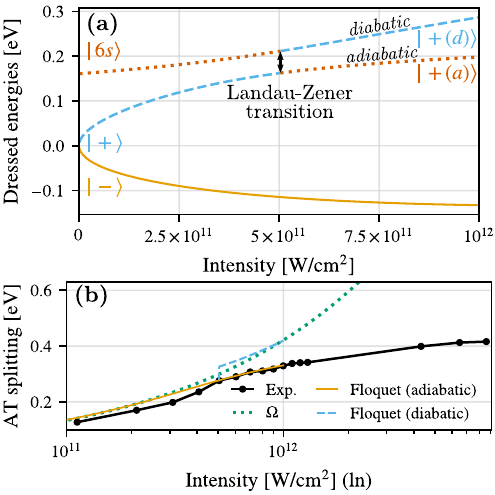}
    \caption{(a) Dressed energies of potassium for a linearly polarized infrared field, resonant with the $4s$-$4p$ transition. As the dressed states $\ket{\pm}$ (blue dashed and solid yellow, respectively) are repelled, the $\ket{+}$ state collides with the dressed intruder state $\ket{6s}$ (red dotted). This constitutes the VSC regime. If a system follows the $\ket{+}$ state to higher intensities, it can either take the adiabatic path to $\ket{+(a)}$ (red dotted), or the diabatic path to $\ket{+(d)}$ (blue dashed). (b) Autler-Townes (AT) splitting, extracted from the experiment (solid black with circles) and compared to the Rabi frequency $\Omega$ (green dotted), and Floquet results. The splittings from Floquet theory are obtained by subtracting the energies of $\ket{+(a)}$ and $\ket{-}$ (adiabatic, solid yellow) as well as $\ket{+(d)}$ and $\ket{-}$ (diabatic, dashed blue).}
    \label{fig:floquetandsplitting}
\end{figure}

\textit{Introduction}---Two-level systems strongly coupled by resonant light are at the heart of quantum optics and quantum technology \cite{jaynesComparisonQuantumSemiclassical1963, shoreJaynesCummingsModel1993, friskkockumUltrastrongCouplingLight2019}. As the coupling between light and matter is increased, the well-known Jaynes-Cummings dynamics gradually deviates towards the ultrastrong coupling regime. However, the assumption of a two-level material also breaks down when the two dressed states $\ket{\pm}$ are shifted over such a wide range that one of their energies collide with intruder states in the system. This regime is known as the {\it very-strong coupling} (VSC) regime in cavity quantum electrodynamics \cite{khurginExcitonicRadiusCavity2001, brodbeckExperimentalVerificationVery2017}. In semiclassical physics, increasing the intensity of a coherent laser field provides an alternative knob to control such couplings. For instance, population {dynamics} due to light-matter coupling and the instantaneous electric field can stand on equal footing---providing a link between ultrastrong coupling and attosecond physics \cite{bruhnkeGiantCounterrotatingOscillations2025}.

Semiclassical strong-field phenomena include above-threshold ionization (ATI) and high-order harmonic generation (HHG) and provide the foundation for attosecond science \cite{agostiniNobelLectureGenesis2024}. Attosecond transient absorption spectroscopy can provide information about laser-driven bound electron dynamics,  {\it i.e.}, bright and dark states, Autler-Townes (AT) structures {in strong coupling}, and control of autoionization Fano lineshapes \cite{lohFemtosecondInducedTransparency2008, ottLorentzMeetsFano2013, beckProbingUltrafastDynamics2015, kaldunObservingUltrafastBuildup2016a, grusonAttosecondDynamicsFano2016a}. Alternatively, non-linear photoelectron spectroscopy allows for studies of attosecond time delays \cite{dahlstromIntroductionAttosecondDelays2012} and coherent emission from atoms in strong coupling {\cite{nandietal.ObservationRabiDynamics2022, zhangEffectNonresonantStates2022, nandietal.GenerationEntanglementUsing2024}}.

In this letter, we propose to study the semiclassical VSC regime on ultrafast time scales. This opens the door to laser-engineered hybrid systems with dynamical populations that undergo Landau-Zener-like transitions. While Floquet theory provides the quasi-stationary basis of the hybrid light--matter system \cite{shirleySolutionSchrodingerEquation1965, dreseFloquetTheoryShort1999}, the competition between adiabatic and nonadiabatic processes is currently a subject of interest \cite{ikedaFloquetLandauZenerInterferometryUsefulness2022} with applications in solid state systems, {\it e.g.}, metals \cite{yenObservationNonadiabaticLandauZener2026}, graphene \cite{higuchiLightfielddrivenCurrentsGraphene2017}, and topological insulators \cite{baykushevaStrongfieldPhysicsThreedimensional2021}. {Here, we study the VSC regime in a gas of alkali atoms driven by a linearly polarized coherent laser field using energy- and angle-resolved photoelectrons.} This system allows us to perform quantitative, time-dependent simulations that are required to capture the dynamics from strong coupling to VSC on an ultrafast timescale. Such dynamics have remained sparsely explored \cite{bayerPhaseControlAutlerTownes2023, bruhnkeDressedstateStabilizationAntiresonance2026}. In order to perform ultrafast sensing of the VSC dynamics in potassium, we utilize energy- and angular-resolved measurements of photoelectrons from direct and ATI emission. Atomic units are used unless otherwise stated: $e = \hbar =  m = 4\pi\epsilon_0 = 1$.

\textit{Experimental methods}---The potassium atoms generated from an effusive beam source are irradiated by an $\SI{800}{\nano\meter}$ femtosecond laser with a pulse duration of $\SI{50}{\fs}$ (full width at half maximum, FWHM). Photoelectrons produced via multiphoton ionization are detected with a Velocity-Map-Imaging (VMI) apparatus~\cite{chandlerTwodimensionalImagingStateselected1987, eppinkVelocityMapImaging1997}. To confine the laser-atom interaction volume, a thin slit ($\SI{0.5}{\milli\meter}$) is mounted before the atoms fly into the interaction and detection region. The detailed experimental setup used in this work has been described in previous papers~\cite{liuVibrationallyResolvedAbovethreshold2019, huSubopticalcycleElectronDynamics2020,liIonizationPhaseShiftsTwo2025,liRevealingHiddenMagneticSublevel2026}.

\textit{Theoretical methods}---Our calculations are based on a single-active electron model potential for potassium \cite{klapischProgramAtomicWavefunction1971}. We solve the time-dependent and time-independent Schrödinger equation for this model potential using exterior complex-scaling on a grid with B-splines \cite{simonDefinitionMolecularResonance1979, forsterComplexBsplines2006}. Floquet simulations {based on complex-scaled parameters from time-independent calculations} are performed in the length gauge, while the time-dependent propagation is performed in the velocity gauge. Photoelectron spectra are obtained through the time-dependent surface flux (t-SURFF) method \cite{taoPhotoelectronMomentumSpectra2012}. ATI processes provide an additional resource for information of the bound dynamics at larger photoelectron energies \cite{lagattutaAbovethresholdIonizationAtomic1993}.
{In the calculations, we tune the frequency to the field-free resonance $\omega = \SI{1.62}{\eV}$ and choose a pulse length of $\SI{50}{\fs}$.}

\textit{Intensity-resolved energy splitting}---In alkali atoms, the ground state can typically be coupled to the lowest excited state via near-infrared fields, while the same excited state undergoes two-photon ionization via the intermediate Rydberg states~\cite{wollenhauptControlInterferencesAutlerTownes2003}. {We identify these Rydberg states as potential intruder states that may enable VSC.} For this reason, we propose that alkali atoms provide an ideal experimental platform to study VSC phenomena with intense fields. In Fig.~\ref{fig:floquetandsplitting}(a) we show the relevant dressed energies for potassium in a linearly polarized field that is resonant to the $4s$-$4p$ transition. The $4s$ and $4p$ initially hybridize to the canonical dressed states $\ket{\pm}$ with a splitting that scales with the square-root of the intensity of the field. At the intensity $I_0 = \SI{5e11}{\watt\per\square\cm}$, the $\ket{+}$ state undergoes an {\it avoided crossing} with the dressed $6s$ intruder state. Beyond the avoided crossing, the upper dressed states are labeled as the diabatic and adiabatic states, $\ket{+(a)}$ and $\ket{+(d)}$, respectively. {We note that the field-free $6s$ and $4d$ states are nearly degenerate. However, the $4d$ state barely couples to $4p$  \cite{nandyTransitionPropertiesPotassium2012}. This implies that $4d$ does not participate in the hybridization and that the hybrid system can be approximated as an effective three-level system.}

In Fig.~\ref{fig:floquetandsplitting}~(b) we show experimental measurements of the AT splitting of the photoelectron spectrum compared with theory. The data exhibits a strong deviation from the Rabi frequency $\Omega= z \efield_0$ (dipole moment $z = \SI{2.9}{\au}$ and electric field strength $\efield_0$) as the intensity is increased beyond $\SI{5e11}{\watt\per\square\cm}$, i.e., beyond the avoided crossing. At these intensities, up to $\SI{e12}{\watt\per\square\cm}$, Floquet theory can be used to interpret the splitting: We find that the dynamics is well captured by the energy difference of the states $\ket{+(a)}$ and $\ket{-}$, while the diabatic path in the Floquet picture suggests a larger splitting than supported by the experimental data. This provides evidence for adiabatic dynamics, but because Floquet theory does not provide direct temporal information, the flattening of the splitting could equally well be attributed to depletion effects on the diabatic path. Further, Floquet theory cannot predict if the adiabatic or diabatic path is preferred. When we send in a smooth laser pulse with the maximum intensity exceeding the point of the avoided crossing, the VSC perspective provides an analogy to a Landau-Zener transition. We will populate the $\ket{+(a)}$ and $\ket{+(d)}$ states with a certain ratio that should depend on the speed at which we sweep across the avoided crossing. Providing a tool for sensing these quantum pathways will be the key result in our work.   

Beyond $\SI{e12}{\watt\per\square\cm}$, we see that the measured AT splitting continues to flatten out, deviating dramatically from the Rabi frequency $\Omega$. {These experimental findings remain compatible with depletion effects}: If a significant portion of the electrons is ionized at the peak of the pulse, we should indeed expect a flattening out of the splitting. It is therefore at this stage unclear if the deviations from the two-level model are due to depletion by nonlinear photoionization, macroscopic effects, or the collision with an intruder state in the VSC regime. {In the following, we use energy-resolved photoelectron spectra to identify the dressed states and determine their relative populations. We then employ angular distributions to distinguish ionization via $\ket{+(a)}$ from ionization via $\ket{+(d)}$, providing a signature of the VSC regime.}


\begin{figure}[t]
    \centering
    \includegraphics{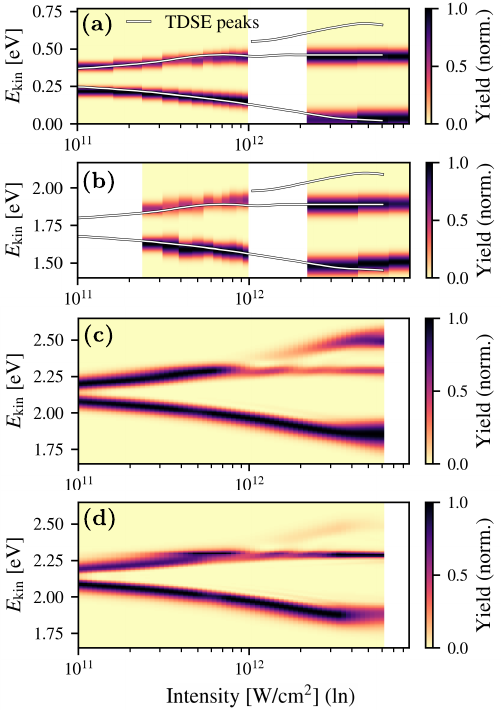}
    \caption{Angle-integrated photoelectron spectra from (a)-(b) experiment and (c)-(d) theory (TDSE + t-SURFF). Panel~(a) shows three-photon ionization and~(b) shows four-photon ionization. The simulated spectra show four-photon ATI using (c) a Gaussian envelope and (d) a Lorentzian envelope. The white space marks a region without experimental data. The experimental intensity scale is calibrated to match the low intensity TDSE results.}
    \label{fig:PESvsIntensity}
\end{figure}
\textit{Photoelectron spectra}---We show the experimental photoelectron spectra for varying peak intensity in panel~(a) for three-photon ionization and panel~(b) for four-photon ionization. In the experimental spectrum, only two dressed states are visibly populated. The splitting between the states first grows according to the usual Rabi dynamics, with a dramatic flattening out after $\SI{e12}{\watt\per\square\cm}$, as seen earlier in Fig.~\ref{fig:floquetandsplitting}(b). Given the inadequacy of Floquet theory at high intensities, we turn to simulations of the time-dependent Schrödinger equation in order to compute photoelectron spectra that can be compared with the experiment.

In Fig.~\ref{fig:PESvsIntensity}~(c) we show photoelectron spectra for the first ATI using a Gaussian envelope, i.e., four-photon ionization from the ground state, as a function of the peak intensity of the laser pulse. The avoided crossing is mapped onto the photoelectron energies, resulting in three visible peaks beyond $\sim \SI{e12}{\watt\per\square\cm}$ that correspond to the $\ket{-}$, $\ket{+(a)}$, and $\ket{+(d)}$ dressed states. Here, the diabatic path is preferred compared to the adiabatic path, being $\sim 1.5$ times stronger. We overlay the peak locations of the simulated spectra on top of the experimental spectra in panel~(a) and~(b). Thus, our time-dependent results provide further evidence for the adiabatic path in the experimental data at high intensities in the VSC regime---beyond the avoided crossing.   

The photoionization process is highly nonlinear in the high-intensity regime, and the exact shape of the laser envelope is expected to have dramatic effects on the photoelectron spectra \cite{rogusResonantIonisationSmooth1986}, resonance fluorescence \cite{boosSignaturesDynamicallyDressed2024}, and ultrafast resonant absorption \cite{ottStrongFieldExtremeUltravioletDressing2019, stenquistMollowlikeTripletsUltrafast2024}. To demonstrate the sensitivity of the Landau-Zener-like dynamics on the pulse envelope, we propagate potassium further with a Lorentzian envelope, which has a slower rise. As shown in Fig.~\ref{fig:PESvsIntensity}(d), using a Lorentzian envelope {yields the three peaks at the same photoelectron energies, but} suppresses the diabatic path to $\sim 3\%$ strength of the adiabatic path. Therefore, the Landau-Zener-like dynamics can be controlled by the shape of the envelope, providing ultrafast control of the dynamics at strong-field induced avoided crossings. Naturally, the FWHM constitutes another control knob that plays a paramount role in the quantum control over the avoided crossing. To substantiate this claim, we provide calculations in the {Supplemental Material}, comparing two different pulse lengths~\cite{SeeSupplementalVeryStrongCoupling}. 

{We note that the exact intensity scale of the experiment is unknown. It has been rescaled in order to best match the low intensity part of the TDSE simulations. It is not possible to scale the data to match the diabatic splitting from TDSE.} The raw experimental spectra contained an auxiliary middle peak stemming from a pre-pulse that induces spin-orbit coupling. Since we are only interested in the dynamics generated by the main pulse, which is too short to induce spin-orbit dynamics, the auxiliary peak has been removed. For the {unsubtracted} spectrum, we refer to the Supplemental Material \cite{SeeSupplementalVeryStrongCoupling}.

\begin{figure}[t]
    \centering
    \includegraphics{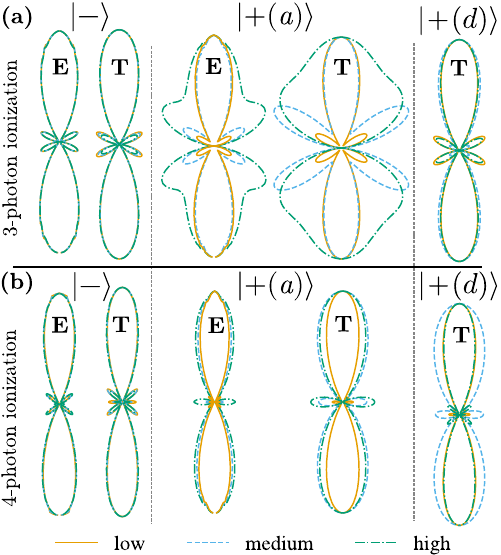}
    \caption{Angular momentum diagrams for (a) three-photon ionization and (b) four-photon ionization of potassium. We mark the experimental data by a bold E, and the theoretical data by a bold T. The results were obtained by integrating around the energy of the $\ket{-}$ peak (left column), $\ket{+(a)}$ peak (middle column), and $\ket{+(d)}$ peak (right column). In the experiment, {$\ket{+(a)}$ refers to the upper of the two peaks.} The results are compared for three peak intensities: Low (solid yellow with $I_0^\mathrm{(theo.)} = \SI{1.3e11}{\watt\per\square\cm}$ and $I_0^\mathrm{(exp.)} \sim \SI{2.4e11}{\watt\per\square\cm}$), medium (dashed blue with $I_0^\mathrm{(theo.)} = \SI{1.0e12}{\watt\per\square\cm}$ and $I_0^\mathrm{(exp.)} \sim \SI{1.3e12}{\watt\per\square\cm}$), and high (dash-dotted green with $I_0^\mathrm{(theo.)} = \SI{6.0e12}{\watt\per\square\cm}$ and $I_0^\mathrm{(exp.)} \sim \SI{8.6e12}{\watt\per\square\cm}$). All diagrams are plotted on the same axes with equal aspect ratio.}
    \label{fig:flowers}
\end{figure}

\textit{Angular momentum distributions}---We require evidence that the anomalous AT splitting observed in the experiment is a signature of the VSC regime, {as opposed to depletion or macroscopic effects}. This creates the need to experimentally differentiate between the photoelectrons that are emitted due to ionization from $\ket{+(a)}$ and $\ket{+(d)}$. To this end, we compare the photoelectron angular distributions obtained from experiment and theory in Fig.~\ref{fig:flowers} at three peak intensities; low, medium, and high (see Figure caption for exact values). In the $|-\rangle$ energy range, we observe partial waves consistent with non-resonant {two-photon} ionization from the $4p$ state for all intensities. For three-photon ionization {from $4s$}, the photoelectrons have a predominantly $f$-wave character, while for four-photon ionization, they have a predominantly $g$-wave character. This is in accordance with Fano's propensity rule \cite{fanoPropensityRulesAnalytical1985}, which favors transitions to higher angular momenta in photoionization \cite{bustoFanosPropensityRule2019}. In contrast, in the $|+\rangle$ energy range, we observe a dramatic transition from high angular momentum at low intensity to low angular momentum at high intensity. While Fano's propensity rule is followed at low intensities, the avoided crossing at medium intensities opens up an ionization pathway via the $6s$ state. This leads to very strong $p$-wave contributions defying Fano's propensity rule. This is smoking gun evidence for the VSC regime, driven by a single pulse. In this way, the energy-resolved photoelectron angular distributions can be applied for the sensing of ultrafast coherent dynamics in the VSC regime. Experiment and theory agree remarkably well for the $\ket{-}$ and $\ket{+(a)}$ peaks, both for three- and four-photon ionization, and for the different intensities.

\begin{figure}[t]
    \centering
    \includegraphics{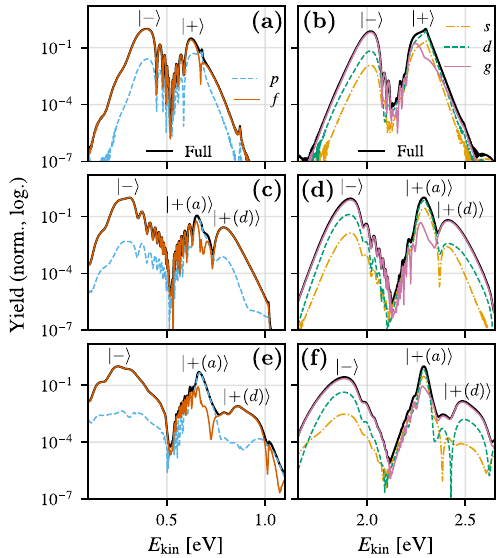}
    \caption{Simulated photoelectron spectra due to a Lorentzian pulse envelope, decomposed into their angular components by projection onto spherical harmonics. The left column shows three-photon ionization, while the right column shows four-photon ionization. The upper row is for low peak intensity, the middle row for medium peak intensity, and the lower row for high peak intensity. We refer to the main text for exact intensity values. }
    \label{fig:partialwaveresolved}
\end{figure}

To further motivate the different partial-wave signatures of the $\ket{+(a)}$ and $\ket{+(d)}$ peaks, we project the theoretically calculated photoelectron amplitudes onto the set of spherical harmonics. In this way, we obtain partial-wave resolved photoelectron spectra, shown in Fig.~\ref{fig:partialwaveresolved} for a Lorentzian pulse envelope. We refer to the {Supplemental Material} for theoretical results with a Gaussian pulse envelope \cite{SeeSupplementalVeryStrongCoupling}. The left and right columns show results for three- and four-photon ionization, respectively. In the upper row with the peak intensity $I_0 = \SI{4.8e11}{\watt\per\square\cm}$ right before the avoided crossing, the left peak $\ket{-}$ is dominated by the $f$-wave for three-photon ionization and $g$-wave for four-photon ionization. In panel~(a), the right peak is clearly $f$-wave, with a small shoulder dominated by the $p$-wave. This shoulder is caused by ionization from the encroaching dressed $6s$ state. Since the ATI spectrum in panel~(b) samples a narrower intensity region, the right peak is not as well resolved, but the partial-wave component analysis shows that the peak is composed of $s$, $d$, and $g$ contributions. At $I_0 = \SI{2.0e12}{\watt\per\square\cm}$, in the middle row, the avoided crossing has taken place and it is resolved for both the three- and four-photon ionization. In panel~(c), the $\ket{+(a)}$ peak is dominated by a $p$-wave, but is at the same energy range as the interference fringes that stem from different emission times in the Rabi oscillations and are associated with the {number of completed Rabi cycles} \cite{rogusResonantIonisationSmooth1986, csehiExactAnalyticCharacterization2026}. 
The $\ket{+(d)}$ peak is dominated by the $f$- and $g$-wave for three- and four-photon ionization, respectively. At the highest intensity $I_0 = \SI{6.0e12}{\watt\per\square\cm}$ in the bottom row, the interference fringes become washed out as depletion begins to dominate the dynamics. 

Our theoretical results indicate therefore that for three-photon ionization, the high energy photoelectron adiabatic peak $\ket{+(a)}$ experiences a change of angular momentum from $f$ to $p$ due to the ionizing transition $6s\rightarrow \epsilon p$ in the VSC regime. The diabatic peak $\ket{+(d)}$ remains an $f$-wave, as does the low-energy peak $\ket{-}$, due to non-resonant two-photon ionization $4p\rightarrow\rightarrow\epsilon f$.

{\it Conclusions---}We have presented experimental evidence for adiabatic transitions in the VSC regime in potassium. {The VSC regime is enabled by the $6s$ intruder state, which hybridizes with the upper dressed state of the $4s$-$4p$ system.} Since {ionization via the} $6s$ goes against Fano's propensity rule, adiabatic dynamics were revealed by a change in angular distributions of the photoelectrons. The conclusions are supported by Floquet theory and simulations of the TDSE, showing the crucial role of the pulse envelope: For fast-rising envelopes (\textit{e.g.}, Gaussian) the diabatic pathway is preferred, while for slowly-rising envelopes (\textit{e.g.}, Lorentzian) the adiabatic pathway is preferred. Our study establishes alkali atoms as a platform to study ultrafast dynamics caused by VSC, where an intense pulse simultaneously senses the underlying dynamics through angular-resolved measurements. In upcoming work, pulse shaping techniques can be employed in order to control the ratio between the adiabatic and diabatic pathways, tuning the Landau-Zener parameter on ultrafast timescales. Complementarily, this could pave the way towards studies of Landau-Zener-Stückelberg interferometry \cite{ikedaFloquetLandauZenerInterferometryUsefulness2022}, where the system is driven over the avoided crossing multiple times. As our theoretical results indicate, a central challenge for such schemes will be to manage the depletion of alkali atoms at high intensities, because interference effects can be suppressed by depletion.

\textit{Acknowledgements}---JMD acknowledges support from the Knut and Alice Wallenberg Foundation (Grant No. 2024.0212) and the Swedish Research Council (Grant No. 2024-04247). DJD and DDZ acknowledge support from the Key Program of the National Natural Science Foundation of China (No. 12134005, and 12334011), and  the Major Research Plan of the National Natural Science Foundation of China (No. 92461301).

\bibliography{MyLibrary}

\end{document}